\documentclass[letterpaper,twocolumn,10pt]{article}
\usepackage{usenix}
\usepackage{amsmath,amssymb,amsfonts}
\usepackage{algorithmic}
\usepackage{graphicx}
\usepackage{textcomp}
\usepackage{xcolor}

\usepackage{comment}
\usepackage{epsfig,endnotes}
\usepackage{multirow,makecell,colortbl,nicematrix}
\usepackage{soul}
\usepackage{breakurl}
\usepackage{url} 
\usepackage{xspace}
\usepackage{courier}
\usepackage{colortbl}
\usepackage{enumitem}
\usepackage{circledsteps}
\usepackage{pgfplots}
\usepackage{graphics}
\usepackage{calculator}
\usepackage{multirow}
\usepackage{calc}
\usepackage{pifont}
\usepackage{tikz}
\usepackage{graphicx}
\usepackage{subfig}
\usetikzlibrary{patterns}

\newcommand{\sys}{\textsc{{Safira}}\xspace}
\newcommand{\sst}{\textsc{{SST}}\xspace}
\newcommand{\shm}{\textsc{{SHW}}\xspace}

\def\BibTeX{{\rm B\kern-.05em{\sc i\kern-.025em b}\kern-.08em
    T\kern-.1667em\lower.7ex\hbox{E}\kern-.125emX}}
    
\begin{document}

\title{SAFIRA: A Security Microarchitecture for Dynamic and Trustworthy I/O Sharing in Autonomous Systems}
\author{Fatemeh Arkannezhad, Nader Sehatbakhsh\\
 	 University of California, Los Angeles, CA, USA
  }

\maketitle

\begin{abstract}
As autonomous vehicles evolve into increasingly interconnected and cooperative systems, they must support multiple, potentially untrusted software components and stakeholders sharing sensing, computation, and I/O resources. This shift from isolated, single-purpose platforms to \textit{multi-tenant autonomous systems} enables collaborative perception and more flexible functionality, but also introduces fundamental security challenges. In particular, shared resources must remain protected against unauthorized access and interference, even when privileged system software is compromised, without violating the stringent latency requirements of real-time autonomous operation.
Existing hardware-based isolation mechanisms, such as trusted execution environments (TEEs), and software-based access controls provide important security foundations but lack the combination of \textit{fine-grained I/O isolation, temporal exclusivity, and dynamic policy enforcement} required by these emerging systems. Addressing these limitations calls for a new \textit{microarchitectural} approach that moves security-critical enforcement out of the untrusted software stack while retaining runtime flexibility.

We present \sys, a \textit{lightweight hardware--software security architecture} designed as a dedicated \textit{security ECU} for autonomous vehicle systems. \sys enables \textit{fine-grained, hardware-enforced access control} over shared sensors and I/O resources, supporting both static permissions and authenticated runtime policy updates. By combining a \textit{hardware I/O isolation module} with a \textit{minimal trusted runtime} for secure context switching and policy management, \sys preserves spatial and temporal isolation even under a fully compromised host operating system, while minimizing enforcement latency and trusted computing base complexity.
We implement \sys on an FPGA-based RISC-V platform running Zephyr RTOS with multiple sensor modalities. Our evaluation shows that \sys incurs only \textit{6.45\% software} and \textit{11.9\% hardware overhead}, while enabling \textit{trustworthy, low-latency, and dynamically adaptable sensor sharing} across mutually untrusted tasks. The full implementation is \textit{open-sourced}.

\end{abstract}


\section{Introduction} \label{sec:intro}

Progress in sensing, communication, and embedded computing has enabled a new class of autonomous systems that rely on real-time \textit{collaborative perception}~\cite{sparks2017route,bae2022spacelord,shen2020drift,hu2021automated} and \textit{multi-modal sensing}~\cite{kahn2019internet,kim2014multivehicle}. In modern deployments, particularly in autonomous vehicles and emerging \textit{software-defined vehicles (SDVs)}, this trend transforms systems from isolated, single-purpose platforms into interconnected, \textit{multi-tenant environments}. In these settings, heterogeneous components from different vendors exchange raw sensor data and inference outputs to extend perception range and improve safety. For instance, vehicles share camera and LiDAR streams to enhance situational awareness and decision-making~\cite{qiu2018avr,cui2022coopernaut,chen2019f,zhang2021emp}.

\begin{figure}[t]
\centering
\includegraphics[width=0.95\columnwidth]{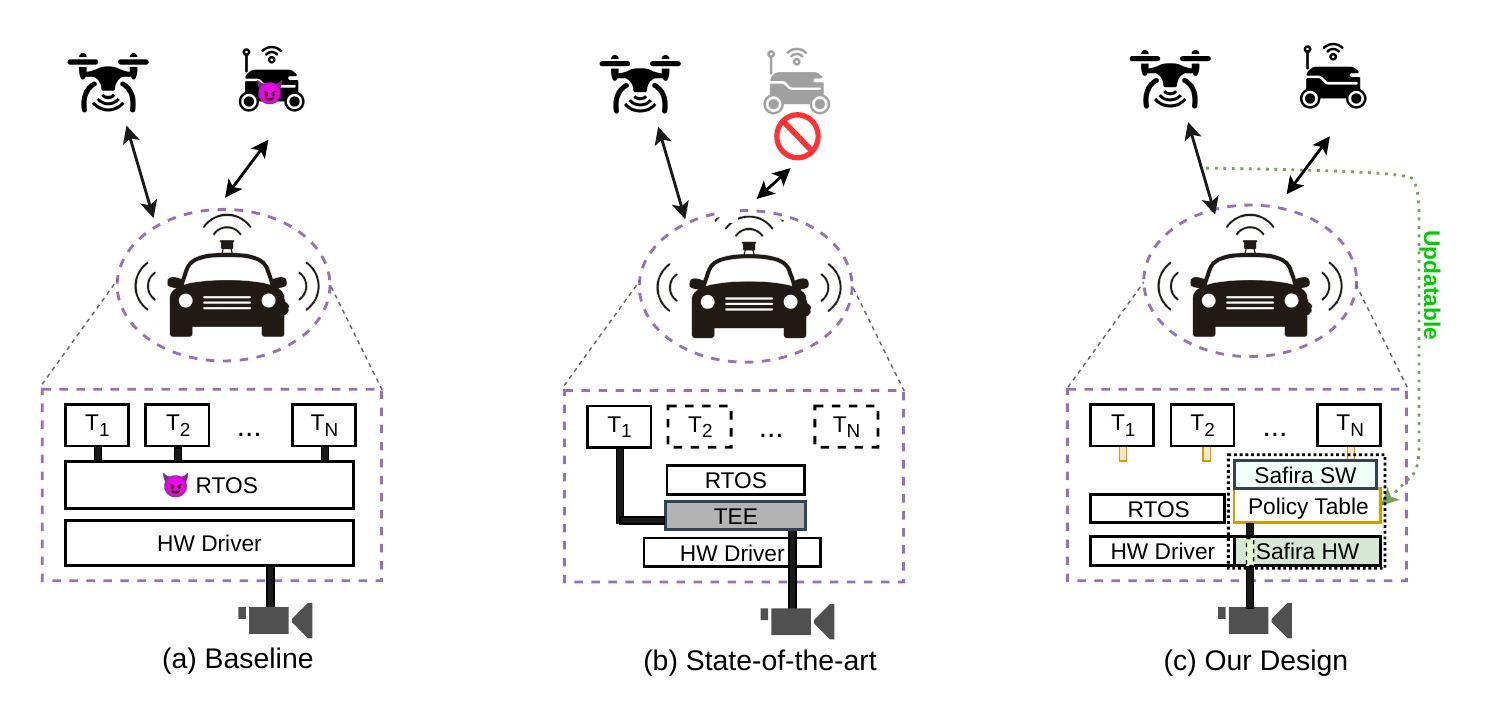}
\vspace{-3pt}
\caption{(a) Prior work secures a static I/O channel between a sensor (e.g., camera) and (b) a trusted execution environment (TEE). (c) \sys's hardware–software co-design enables fine-grained, multi-user access enforcement in hardware with secure context management in software, supporting dynamic and trustworthy sensor sharing.}
\vspace{-5pt}
\label{fig:over}
\end{figure}

While this paradigm enables richer functionality, it also introduces a fundamental challenge: \textit{sensor and I/O resources are now shared across mutually untrusted tasks and stakeholders}. Ensuring the \textit{integrity, confidentiality, and availability} of such shared data becomes critical, as compromised or malicious software can manipulate sensor streams, leak sensitive information, or disrupt system operation~\cite{fuchs2020hip,wang2026davos,rodrigues2022smartfusion2,wolf2011design}, as shown in Figure~\ref{fig:over}(a).

Traditionally, the operating system (OS) serves as the central authority for mediating I/O access, handling interrupts, enforcing isolation, and managing device drivers~\cite{petracca2019entrust,clements2018aces,costan2016sanctum}. However, relying on the OS as a trusted boundary is increasingly untenable. \textit{First}, modern OS kernels are large and complex, making them susceptible to vulnerabilities; a single \textit{kernel compromise} can expose or corrupt sensor data paths. \textit{Second}, in multi-tenant environments such as SDVs, systems execute software from \textit{multiple mutually untrusted stakeholders} (e.g., perception, diagnostics, third-party services). In such settings, OS-level isolation alone cannot provide strong, end-to-end guarantees for secure sensor sharing.

To address these limitations, both academia and industry have introduced Trusted Execution Environments (TEEs)~\cite{costan2016intel,suh2003aegis}, which reduce the trusted computing base (TCB) by isolating sensitive code and providing hardware-backed guarantees such as remote attestation~\cite{mccune2010trustvisor,nunes2019vrased,eldefrawy2017hydra,dushku2020sara,seshadri2004swatt,abera2016c}. While TEEs improve confidentiality and integrity for trusted applications, they fall short in supporting \textit{secure and flexible I/O sharing}. In particular, baseline TEE abstractions provide limited control over peripheral access, interrupt handling, and task-level scheduling, capabilities that are essential for real-time autonomous systems.

Moreover, existing TEE-based approaches secure sensor I/O by establishing a trusted channel between a device and a \textit{single} trusted task~\cite{brasser2015tytan,noorman2017sancus,grisafi2022pistis,wang2022rt,alder2021aion}. This model implicitly assumes a \textit{static binding} between sensors and applications (see Figure~\ref{fig:over}b). In contrast, modern autonomous systems require \textit{dynamic, time-shared access} to sensors across multiple tasks and stakeholders. For example, perception, diagnostics, and remote monitoring services may all require access to the same sensor streams at different times, under different policies.

As a result, existing architectures fundamentally lack two key capabilities: \textit{(i)} fine-grained \textit{temporal exclusivity} across mutually untrusted tasks, and \textit{(ii)} \textit{runtime adaptability} of access policies without system reboot or reconfiguration. Without these properties, current solutions cannot support the dynamic and multi-tenant nature of SDV and autonomous system workloads.

\begin{table*}[]
\centering
\caption{Our method, \sys, compared to related works.}
\label{tab:work}
\resizebox{1.7\columnwidth}{!}{%
\begin{NiceTabular}{|c||c|c|c|c|ccc|c|}
\CodeBefore 
   \rowcolor[HTML]{e3e3e3}{4,6}
   \rowcolor[HTML]{BFBFBF}{1,2} 
\Body
\hline
& & & & & \Block{1-3}{I/O} & \\
\cline{6-8}
\multirow{-2}{*}{Method} & \multirow{-2}{*}{Platform} & \multirow{-2}{*}{Type} & \multirow{-2}{*}{Availability} & \multirow{-2}{*}{Multi User} & Exclusive & Dynamic & Fine-grained & \multirow{-2}{*}{Open Source} \\
\hline
PISTIS~\cite{grisafi2022pistis} & TI MSP430 &          Software & \ding{55} & \ding{55} & \ding{55} & \ding{55} & \ding{55} & \ding{51} \\
RT-TEE~\cite{wang2022rt} & ARMv8-M (OP-TEE) &         Software & \ding{51} & \ding{51} & \ding{51} & \ding{55} & \ding{55} & \ding{51} \\
SANCUS 2.0~\cite{noorman2017sancus} & TI MSP430 &        Hybrid & \ding{55} & \ding{55} & \ding{55} & \ding{55} & \ding{55} & \ding{51} \\
Aion~\cite{alder2021aion} & TI MSP430 (Sancus TEE) &     Hybrid & \ding{51} & \ding{51} & \ding{51} & \ding{55} & \ding{55} & \ding{51} \\
TyTAN~\cite{brasser2015tytan} & Intel Siskiyou Peak & Hybrid & \ding{55} & \ding{51} & \ding{55} & \ding{55} & \ding{55} & \ding{55} \\
\rowcolor{green!25}  
\sys(ours) & NEORV32 (RISC-V) & Hybrid & \ding{51} & \ding{51} & \ding{51} & \ding{51} & \ding{51} & \ding{51} \\ 
\hline
\end{NiceTabular}
}
\end{table*}

To overcome these limitations, we present \sys, a secure hardware–software architecture that enables \textit{fine-grained, dynamic, and trustworthy I/O sharing} in real-time, multi-tenant embedded systems. 
Inspired by the growing adoption of hardware roots of trust (RoTs) in modern SoCs (e.g., Caliptra~\cite{caliptra} and OpenTitan~\cite{opentitan,johnson2018titan}), we envision \sys as a dedicated \textit{security ECU} that extends hardware-backed trust beyond secure boot and attestation to the runtime protection of shared I/O resources. By decoupling security-critical enforcement from the main computing platform, this architecture provides an independent trust boundary for fine-grained access control, even when the host software is compromised. Unlike prior designs that rely primarily on software isolation, \sys enforces I/O protection \textit{within the device itself} through a tightly integrated hardware–software co-design.

At its core, \sys combines two key components:
(i) a \textbf{Secure Hardware Module (\shm)} that mediates all sensor accesses, enforces per-task I/O policies, and preserves sensor state integrity across context switches, and
(ii) a \textbf{Secure Software Task (\sst)} that provides a minimal trusted runtime to manage secure I/O interactions, handle interrupts, and coordinate authenticated policy updates at runtime.
Together, these components enable low-latency enforcement with minimal TCB expansion while remaining compatible with commodity RTOSes and existing automotive software stacks. Figure~\ref{fig:over} illustrates how \sys departs from traditional TEE-based approaches by supporting dynamic, multi-user sensor sharing rather than static, single-task bindings.




\noindent\textbf{Contributions.} Compared to the state of the art, we make the following contributions:
\begin{enumerate}[leftmargin=*]
\setlength\itemsep{1pt}

\item \textbf{Hardware-enforced secure I/O isolation.}
We introduce a lightweight security microarchitecture that enforces fine-grained spatial and temporal I/O isolation across mutually untrusted tasks, independent of the host OS. By integrating hardware-based task monitoring, access control, and secure state management, \sys adds only \textit{2 cycles} to secure I/O accesses and \textit{3 cycles} to domain switches, enabling low-latency protection for real-time autonomous systems.

\item \textbf{Trusted runtime for dynamic policy enforcement.}
We design a minimal trusted runtime that coordinates secure context switching, interrupt handling, and authenticated policy updates without rebooting the system. Our hardware--software co-design enables atomic policy reconfiguration in only \textit{540 cycles} ($10.8\,\mu s$ at 50\,MHz), supporting dynamic resource sharing and revocation across mutually untrusted tasks.

\item \textbf{End-to-end implementation and evaluation.}
We implement \sys on an FPGA-based RISC-V SoC running Zephyr RTOS and evaluate configurations supporting up to \textit{10 tasks}. The design incurs only \textit{11.9\% hardware overhead}, less than \textit{2\% power overhead}, and requires a \textit{6.9\,KB trusted runtime}. An end-to-end case study demonstrates secure multi-tenant sensing and dynamic policy updates in approximately \textit{70\,$\mu$s}, validating the efficiency of \sys for real-time autonomous systems.
\end{enumerate}


\section{Related Work} \label{sec:back}

Prior work has extended Trusted Execution Environment (TEE) concepts to strengthen I/O protection in embedded and cyber-physical systems, spanning a spectrum from software-only approaches to hardware–software co-designs. These systems differ in their trade-offs between portability, performance, and the strength of their security guarantees.

\textbf{Software-based approaches.} Systems such as PISTIS~\cite{grisafi2022pistis} implement security services entirely in software, providing isolation and attestation without requiring hardware modifications. While portable and easy to deploy, these designs incur non-trivial runtime overhead and rely on the underlying system software for enforcement. Consequently, they remain vulnerable to kernel-level attacks, including denial-of-service (DoS) and timing interference, limiting their effectiveness as a strong security boundary for I/O protection.

\textbf{Hardware–software co-designs.} A line of work including TrustLite~\cite{koeberl2014trustlite}, TyTAN~\cite{brasser2015tytan}, Sancus 2.0~\cite{noorman2017sancus}, Aion~\cite{alder2021aion}, and RT-TEE~\cite{wang2022rt} introduces lightweight hardware extensions to enforce program isolation and support real-time execution. By reducing the trusted computing base (TCB) and moving critical enforcement into hardware, these systems improve both security and timing determinism. However, they largely adopt a \textit{static trust model}, where peripherals are bound to specific trusted tasks at design time, limiting flexibility in dynamic and multi-tenant environments~\cite{sang2025portal,wang2024cage,wang2026sok}.

\textbf{Automotive security architectures.} In the automotive domain, security is typically anchored in \textit{hardware security modules (HSMs)} integrated within ECUs or deployed as secure gateways~\cite{wolf2011design}. These mechanisms provide cryptographic primitives, secure boot, key management, and secure communication across in-vehicle networks~\cite{el2024special,ewert2025lightweight,nabeel20202,zhu2020enabling,sami2024advancing,zhang2023sipguard,henkes2024evaluating,raj2026sentry}. Emerging software-defined vehicle (SDV) architectures further rely on centralized gateways and domain/zonal controllers to mediate communication and enforce access policies across heterogeneous ECUs~\cite{garofalo2025reliable}. While effective for establishing a \textit{root of trust} and securing inter-ECU communication, these approaches operate primarily at the \textit{network and system level}. They do not provide fine-grained control over how individual software tasks access shared sensors and actuators within an ECU, nor do they enforce temporal isolation or per-task I/O policies in the presence of compromised system software.

\smallskip
\noindent
\textbf{Limitations.} Across these domains, existing systems lack key capabilities required by modern multi-tenant autonomous systems. In particular, most prior approaches cannot:
\textit{(1)} \textbf{Time-share I/O devices} among mutually untrusted tasks while preserving isolation;
\textit{(2)} \textbf{Enforce fine-grained, per-task access control} beyond coarse secure/non-secure partitioning; or
\textit{(3)} \textbf{Adapt access policies at runtime} without reboot or system reconfiguration.

\smallskip
\noindent
\textbf{Our approach.} \sys addresses these limitations by introducing a unified hardware–software architecture that brings \textit{fine-grained I/O enforcement inside the ECU}. By combining hardware-enforced policy checks with a minimal trusted runtime for secure context management, \sys enables both \textit{temporal exclusivity} across mutually untrusted tasks and \textit{dynamic policy reconfiguration} at runtime. This design complements existing automotive security primitives by extending protection from inter-ECU communication to \textit{intra-ECU I/O sharing}. A comparative summary is shown in Table~\ref{tab:work}.

\section{Motivation and Design Goals} \label{sec:mot}
\begin{figure}[t]
    \centering
    \includegraphics[width=.9\columnwidth]{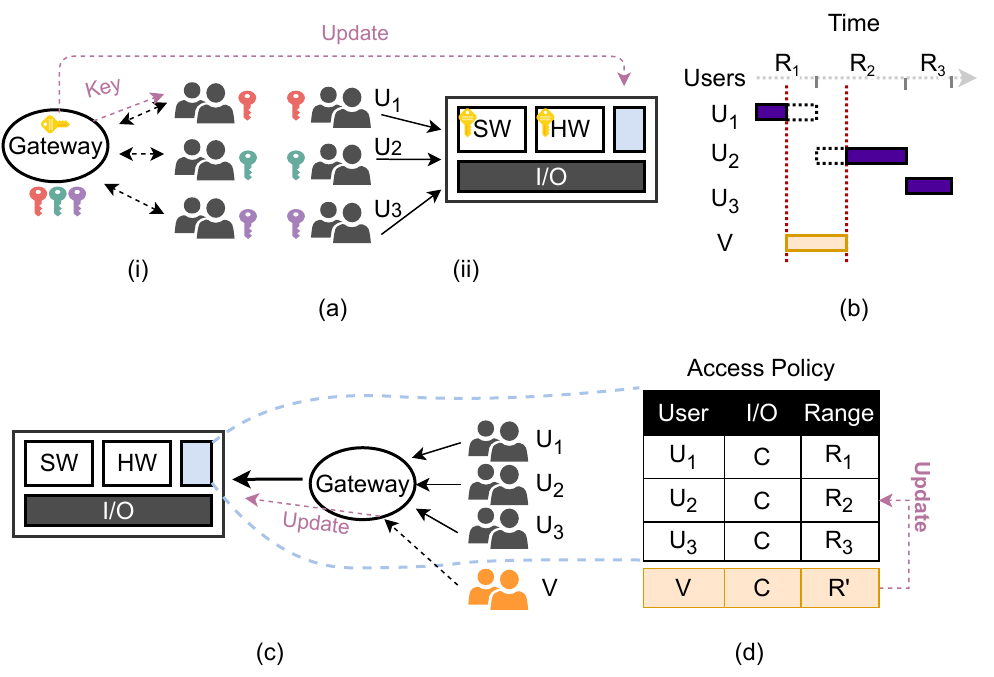}
    
    \caption{For trustworthy I/O, temporal and spatial access policies are needed to handle multiple users ($U_1-U_3$). This access policy must be dynamically updated to allow a temporary visitor, V, to access the sensor securely. (a).i Gateway distributes keys to authenticated Users, (a).ii With these keys, they can directly access the device resources. (b) Showcase examples of scheduling timeline in this scenario. (c) Gateway handling all the access requests. (d) Policy table.}
    \label{fig:scenario}
\end{figure}


We identify two key motivations that drive the design of \sys, reflecting the emerging requirements of autonomous and software-defined vehicle (SDV) systems.

\textbf{A. Strengthening Security under Fixed Access Policies.}
Consider a fleet of autonomous vehicles operating in a smart city. Each vehicle relies on multi-modal sensors to navigate while simultaneously sharing perception data with multiple stakeholders. For example, traffic management systems may periodically access camera feeds for congestion monitoring, while logistics services analyze distance sensors to optimize routing. These interactions are governed by \textit{fixed access policies} that specify which entity may access which sensor and when.

In such environments, the underlying system software (e.g., RTOS or kernel) is both highly privileged and \textit{untrusted}. A single vulnerability can expose or manipulate sensor data streams, compromising both safety and privacy. Existing solutions that rely on software isolation cannot provide strong guarantees in this threat model.

\sys addresses this challenge by enforcing sensor access policies \textit{directly in hardware}, decoupling trusted I/O control from untrusted system software. Through its hardware–software co-design, \sys ensures that:
\textit{(i)} each task accesses sensor data strictly within its assigned permissions;
\textit{(ii)} access is \textit{temporally exclusive}, providing bounded and verifiable execution windows; and
\textit{(iii)} enforcement operates independently of the OS, minimizing the TCB and reducing the attack surface.

This model aligns with emerging automotive architectures, where a dedicated \textit{security ECU} provides a trusted boundary for shared resources across heterogeneous workloads.

\smallskip
\textbf{B. Enabling Dynamic Policy Adaptation.}
While fixed policies are sufficient for many scenarios, modern autonomous systems increasingly require \textit{dynamic reconfiguration}. For instance, in disaster-response deployments, drones and ground robots may temporarily grant sensor access to emergency teams, dynamically shifting permissions as the mission evolves. Similarly, in SDVs, over-the-air updates, fleet services, and third-party applications may require transient access to vehicle sensors and actuators.

Such scenarios demand \textit{secure, real-time policy updates} without system downtime or firmware reconfiguration. However, existing TEE-based mechanisms fundamentally lack this capability, as they rely on static trust relationships and compile-time partitioning.

\sys enables \textit{runtime policy adaptation} by allowing authenticated updates to access policies while the system is operational. Policy changes are validated and enforced in hardware, ensuring that:
\textit{(i)} updates are \textit{authenticated and atomic}, preventing inconsistent or partial enforcement;
\textit{(ii)} ongoing operations complete safely before transitions; and
\textit{(iii)} no data leakage occurs across successive access periods.

This capability is essential for mission-driven and adaptive systems, where access control must evolve in response to environmental conditions, system state, or external stakeholders.

\smallskip
\noindent
\textbf{Summary.}
Figure~\ref{fig:scenario} illustrates two representative deployment settings for \sys:
\textit{(1)} fixed policy enforcement in cooperative but mutually untrusted systems and
\textit{(2)} dynamic policy adaptation in time-varying environments.
In both cases, the system maintains an access policy table (PT) specifying users, permissions, and valid time intervals. 

\begin{figure}
    \centering
    \includegraphics[width=.7\columnwidth]{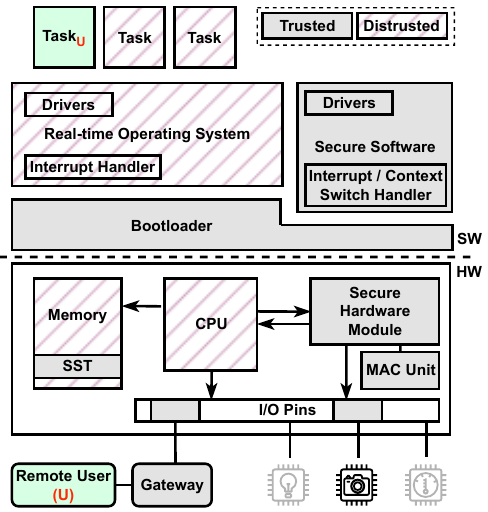}
    \caption{An overview of \sys, other trusted and untrusted components in the system.}
    \label{fig:sys}
\end{figure}

\section{System Design} \label{sec:design}

\noindent\textbf{Threat Model and Assumptions.}
Following prior work~\cite{alder2021aion,wang2022rt}, we assume a \textit{strong software adversary} that can fully compromise any software component outside the device’s trusted computing base (TCB), including the OS and application tasks.

We consider a \textit{remote adversary} whose goal is to gain unauthorized access to sensor data, manipulate I/O behavior, tamper with access policies, or disrupt the availability of shared resources. Hardware-level attacks—such as physical probing, fault injection, or side-channel analysis—are \textit{out of scope}.

We assume a \textbf{multi-tenant execution model} in which tasks from multiple \textit{mutually untrusted users} execute concurrently on the same device. Tasks belonging to the same user are mutually trusted, while tasks across users must be isolated both \textit{spatially} (memory and I/O access) and \textit{temporally} (execution windows). Tasks are provisioned at boot time but may be dynamically activated, revoked, or reconfigured through policy updates during runtime.

A minimal trusted provisioning entity (referred to as the \textit{gateway}) is responsible for device enrollment, key distribution, and policy authorization using standard cryptographic mechanisms~\cite{tian2017smartauth}. After provisioning, the device operates autonomously, and all subsequent policy updates are authenticated using pre-shared keys between the gateway and \sys. We treat the gateway as trusted, but orthogonal to our design; our focus is on enforcing security \textit{within the device}.

\smallskip
\noindent
\textbf{Security Objectives.}
\sys is designed to provide the following guarantees for shared I/O resources:
\begin{itemize}[leftmargin=*,nosep]
\item \textbf{Confidentiality:} Prevent unauthorized access to or leakage of sensor data across tasks or users.
\item \textbf{Integrity:} Ensure the correctness of secure task execution and the authenticity of I/O data and access policies.
\item \textbf{Availability:} Guarantee bounded and fair access to secure I/O resources, even in the presence of compromised system software.
\end{itemize}

\smallskip
\noindent\textbf{Integration with SoC and System Components.}
\sys is designed to operate as a dedicated \textit{security ECU} or tightly integrated security subsystem within a larger SoC-based platform. It interfaces directly with the main CPU/controller and shared I/O peripherals through a privileged hardware interposition layer. In this model, all accesses from the CPU to protected sensors and actuators are transparently mediated by the \shm, which sits on the I/O path and enforces access policies in hardware. The main CPU, running an untrusted RTOS or high-level software stack (e.g., AUTOSAR or Linux-based controllers), issues standard I/O requests without modification; however, \shm selectively gates these requests based on the active task identity and policy table. Secure interrupts originating from protected I/O devices are routed directly to the \sst, bypassing the OS to prevent interception or spoofing. The \sst then coordinates secure context switching and communicates validated data back to authorized tasks through controlled memory interfaces. This design preserves compatibility with existing SoC architectures while establishing \sys as a trusted enforcement point that isolates security-critical I/O operations from the rest of the system, even in the presence of a compromised main controller.

\smallskip
\noindent\textbf{Design Overview.}
\sys integrates a hardware–software trusted module into an embedded system. 
Figure~\ref{fig:sys} illustrates the high-level architecture, including five primary components: 

\noindent\textbf{\textit{(i) Tasks}}
implement system functionality, such as sensing, control, or communication.
They are classified into two categories:
\textit{secure}, which handles protected I/O and requires isolation and integrity guaranties; and
\textit{regular}, which performs non-sensitive functions under the main OS scheduler.

The main OS manages scheduling, interrupts, drivers, and communication for regular tasks, but has \textit{no control over secure I/O operations}, which are fully isolated from the untrusted software stack.

\noindent\textbf{\textit{(ii) System Software.}}
The system software consists of an untrusted (real-time) OS, responsible for regular tasks, and the \textit{Secure Software Task (\sst)}, a minimal trusted runtime component. The \sst is loaded at boot prior to the RTOS and executes as an independent, high-priority task protected by the \shm. It is responsible for:
\textit{(i)} system initialization and cryptographic measurement of the RTOS and secure tasks,
\textit{(ii)} secure interrupt handling and context switching for tasks accessing protected I/O, and
\textit{(iii)} authenticated policy updates and key management.

By relocating I/O management and interrupt handling into the \sst, \sys removes the RTOS from security-critical paths, enabling deterministic and verifiable access control.

\noindent\textbf{\textit{(iii) Secure Hardware (\shm).}}
The \shm enforces all access control decisions in hardware and serves as the trusted mediation layer between the CPU and protected I/O. Its responsibilities include:
\textit{(i)} intercepting and mediating all accesses to secure I/O interfaces,
\textit{(ii)} maintaining and enforcing the access policy table (PT), including task permissions and time windows,
\textit{(iii)} protecting the integrity and confidentiality of the \sst code and data regions, and
\textit{(iv)} performing secure state transitions (e.g., save, cleanup, and restore) during interrupts and task switches.

\begin{table*}[]
\centering
\caption{During execution, \sys goes through multiple phases and activities. The table explains the detailed role of \sys components in each state.}
\vspace{1pt}
\small
\label{tab:events}
\resizebox{2\columnwidth}{!}{%
\begin{NiceTabular}{|c||c|c|c|c|c|}
\CodeBefore 
   \rowcolor[HTML]{BFBFBF}{1} 
   \rowcolor[HTML]{e3e3e3}{3,5}
\Body   
\hline
\rowcolor[HTML]{BFBFBF} 

Component  &  Offline & Initialization   & Run-Time   & Modification    & Task Termination \\
\hline
Gateway/User & 
\begin{tabular}[c]{@{}c@{}} Key Exchange \\Authentication\\ Policy Table Creation \\ Initial Task Management \end{tabular} &  & 
Handling Remote User Requests & 
\begin{tabular}[c]{@{}c@{}} Update Policy Table \\ Communication with SST \end{tabular} &      \\
\rowcolor[HTML]{e3e3e3}
\begin{tabular}[c]{@{}c@{}}Secure Software Task \\    (SST)\end{tabular} & 
Key Exchange 
&\begin{tabular}[c]{@{}c@{}}Cryptographically
Measure\\and Boot RTOS + Tasks\\    Initialize Default Access\end{tabular}     & \begin{tabular}[c]{@{}c@{}}    Secure Communication \\ Secure Interrupt Handling \\ Secure Context Switch \end{tabular}   & \begin{tabular}[c]{@{}c@{}}Communication with Gateway\\    Check HMAC\\   Extract Policy Table\\    Update Hardware Registers\end{tabular}  &   Update Scheduler  \\

\begin{tabular}[c]{@{}c@{}}Secure Hardware Module\\    (\shm)\end{tabular} &  Key Exchange 

&\begin{tabular}[c]{@{}c@{}}Cryptographically
Measure\\    and Boot SST \end{tabular}    & \begin{tabular}[c]{@{}c@{}}Secure I/O Access (Apply Policy)\\    Secure Load/Save-Cleanup \\ Cryptographic Operations\end{tabular}            & Receive Policy (Update Registers)                                                                  & Block Access \\

\rowcolor[HTML]{e3e3e3}
RTOS   &

&           & \begin{tabular}[c]{@{}c@{}}    Task Scheduling \\ Regular Interrupt Handling \\  Context Switch \end{tabular}        &    & \\
\hline
\end{NiceTabular}%
}
\end{table*}

The \shm continuously monitors instruction execution and memory access to identify the active task and ensure that only authorized tasks can initiate or complete I/O operations. It can also revoke or block access when permissions expire or tasks terminate.

\noindent\textbf{\textit{(iv) I/O Devices.}}
The system includes sensors, actuators, and communication interfaces (e.g., UART, GPIO). Secure I/O devices are connected through \shm-controlled interfaces, ensuring that all read/write operations are validated against enforced policies. In contrast, non-secure I/O is managed directly by the RTOS. Secure I/O interrupts are isolated by the \shm and routed directly to the \sst, bypassing the RTOS to prevent interception or spoofing.

\noindent\textbf{\textit{(v) Provisioning and Policy Management.}}
During boot, the \shm and \sst establish a trusted execution baseline through mutual measurement and verification. The device’s access policy table—which specifies authorized users, tasks, and their I/O permissions—is securely initialized. At runtime, the \sst processes authenticated policy updates and reconfigures \shm registers accordingly. This enables dynamic, fine-grained, and time-bounded access control without requiring system reboot or firmware modification.

\section{Multi-User Secure I/O Access} 
\subsection{Static \sys Policy}
\sys operates through five sequential states—\textit{Offline}, \textit{Initialization}, \textit{Run-Time}, \textit{Modification}, and \textit{Task Termination}—involving coordination among the \sst, \shm, RTOS, and remote users. Table~\ref{tab:events} summarizes the events associated with each component across these states.

\noindent\textbf{1) Offline: Provisioning and Policy Setup.}
During the offline phase, a trusted provisioning entity (gateway) establishes the initial trust and configuration of the device. A symmetric key is securely exchanged between the gateway and the \shm using a manufacturer-signed certificate, enabling authenticated communication for future policy updates.

Each user is authenticated and provisioned with a unique task-specific key for secure data exchange. The gateway exclusively manages updates to the \textbf{policy table (PT)}, which defines authorized users, associated tasks, permitted I/O devices, and access durations. Each PT entry includes task identifiers, permissions, and key material. While users may request updates, the gateway validates these requests for correctness and consistency before issuing a signed PT.

This phase completes once the \shm and \sst are provisioned with a verified PT and shared key material.

\noindent\textbf{2) Initialization: Secure Boot and Default Policy Enforcement.}
At boot time, \sys establishes a trusted execution baseline through a two-stage measurement chain:

\textbf{\textit{2.1 \sst Measurement and Loading.}}
The \shm verifies the integrity of the \sst binary before loading it into a protected memory region. This region is read-only to untrusted components and writable only when execution originates from the \sst.

\textbf{\textit{2.2 RTOS and Task Measurement.}}
Once initialized, the \sst measures and verifies the RTOS and all preloaded tasks. Upon successful verification, it installs a fail-safe default PT that disables access to secure I/O until explicit authorization is granted.

Following initialization, the system transitions to the \textit{Run-Time} state, where tasks execute under RTOS scheduling with \shm-enforced access control.

\begin{figure}
\centering
\includegraphics[width=.95\columnwidth]{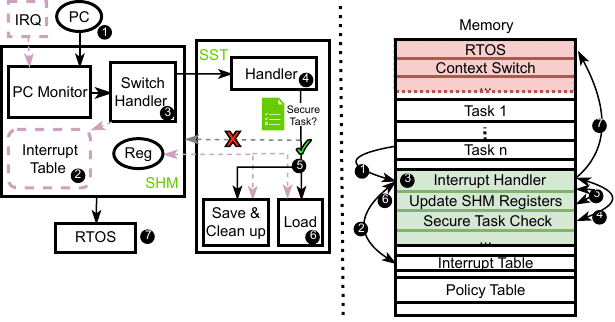}
\caption{\sys \textit{domain switch} event during \textit{run-time}.}
\label{fig:CS}
\end{figure}

\noindent\textbf{3) Run-Time: Secure Execution and Isolation.}
During runtime, \sys handles four types of events: \textbf{(1) Task Execution}, \textbf{(2) Domain Switching}, \textbf{(3) Secure I/O Access}, and \textbf{(4) Secure Communication}.

\textbf{\textit{3.1 Task Execution.}}
The untrusted RTOS schedules regular tasks using standard mechanisms. Secure tasks, however, can access protected I/O only through the \sst and \shm. Execution proceeds normally until a secure interrupt or domain switch event occurs.

\begin{figure}
    \centering
    \includegraphics[width=.7\columnwidth]{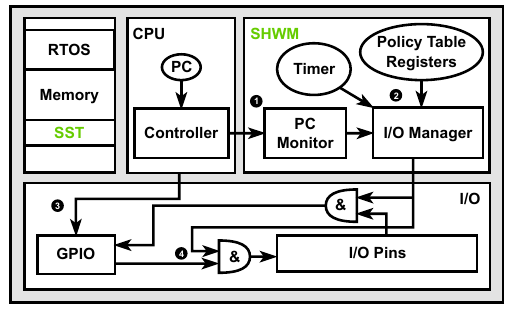}
    
    \caption{\sys Hardware modules in \textit{run-time} state during Secure I/O Access.}
    \label{fig:thw}
    
\end{figure}

\textbf{\textit{3.2 Domain Switching.}}
Domain switches occur between Normal and Secure domains (N–S, S–N, and S–S). \sys employs a hybrid mechanism: latency-critical operations (e.g., state save/restore and cleanup) are handled in hardware by the \shm, while higher-level coordination is managed by the \sst.

As shown in Figure~\ref{fig:CS}, an N–S transition is triggered by a non-maskable interrupt from a secure I/O event or timer. The \shm validates the interrupt and redirects execution to the \sst, preventing OS-level interference. During S–N transitions, the \sst securely saves state, clears sensitive registers, and returns control only after pending operations complete or a bounded timeout is reached. S–S transitions are scheduled internally by the \sst to ensure fairness.

\textbf{\textit{3.3 Secure I/O Access.}}
When a task accesses secure I/O, the \shm enforces access control entirely in hardware (see Figure \ref{fig:thw}):
\textit{(1)} the PC monitor identifies the active task,
\textit{(2)} the I/O manager checks permissions and timing constraints from the PT, and
\textit{(3)} the \shm gates the I/O interface accordingly.

This guarantees that unauthorized access is prevented even if the RTOS or scheduler is compromised.

\textbf{\textit{3.4 Secure Communication.}}
The \sst manages secure communication with remote users independently of the RTOS. Messages are authenticated and encrypted using shared keys, and executed atomically within the \sst to ensure confidentiality and integrity. This mechanism also supports secure actuation, where external commands are verified before execution.

\subsection{Dynamic Access Policy Update}

A key feature of \sys is its ability to update access policies at runtime without rebooting or re-flashing firmware, enabling adaptive and multi-tenant operation.

\begin{figure}
    \centering
    \includegraphics[width=.7\columnwidth]{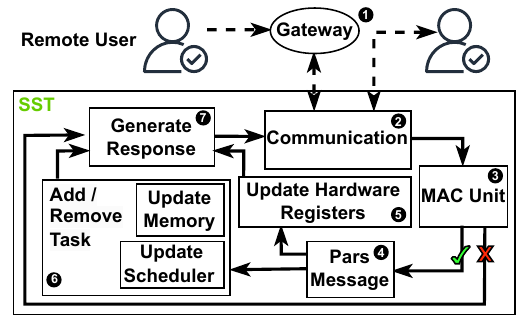}
    \caption{Secure Software Task in \textit{modification} state.} 
    \label{fig:tsw}
\end{figure}

\noindent\textbf{1) Policy Update Verification and Enforcement.}
Policy updates are initiated by a signed request received via the secure channel. Upon arrival, the \shm triggers a transition to the \textit{Modification} state (see Figure \ref{fig:tsw}):
\textit{(1)} the \sst verifies message integrity using a hardware-accelerated MAC unit;
\textit{(2)} valid updates are parsed to extract new PT entries;
\textit{(3)} the updated PT is atomically written into \shm-protected registers, ensuring consistency; and
\textit{(4)} an acknowledgment is returned to the provisioning entity.

\noindent\textbf{2) Task Termination and Revocation.}
To maintain isolation, \sys enforces immediate revocation of unauthorized tasks under two conditions:
\textit{(i)} \textbf{Policy changes}: if updated policies invalidate a task’s permissions, the \sst revokes access and signals the scheduler to terminate or deactivate the task;
\textit{(ii)} \textbf{Time-bound expiry}: the \shm monitors execution windows and triggers an interrupt when limits are exceeded, prompting the \sst to perform secure cleanup and transfer control.

    

This proactive revocation mechanism maintains temporal isolation and prevents lingering access after policy expiration.

\section{Implementation} \label{sec:impl}


\subsection{Hardware}
\label{subc:hardware}

\noindent\textbf{Setup.}
We implement a proof-of-concept prototype on an Intel Cyclone V FPGA using Quartus Prime Lite Edition 22.1 as the synthesis toolchain. The design is deployed on a Terasic DE0-SoC board, integrating the CPU, memory subsystem, \shm, \sst, and I/O peripherals into a single system-on-chip (SoC) configuration.

Our prototype uses the NEORV32 RISC-V processor (version 1.8.6)~\cite{Nolting_The_NEORV32_RISC-V_2023}, a configurable 32-bit, multi-cycle architecture with integrated peripherals and a customizable coprocessor subsystem. The CPU is configured to operate at 50,MHz. For system software, we use Zephyr RTOS (v3.4.99)~\cite{Zephyr_Project}, compiled with the RISC-V GCC toolchain. Both the processor and OS are open-source, enabling full hardware–software co-design and fine-grained security instrumentation.

Although our prototype is built on a RISC-V + Zephyr platform, \sys is \textit{architecture-agnostic} and can be ported to other CPU and RTOS stacks (e.g., automotive SoCs running AUTOSAR or Linux) with minimal changes.

\noindent\textbf{Secure Hardware Module (\shm).}
The \shm is implemented as a hardware extension to the NEORV32 SoC by augmenting its Custom Subsystem. Specifically, significant modifications are made in its \texttt{neorv32\_cfs} (Customization Functional Subsystem), processor core top module, and \texttt{neorv32 \_bootloader\_image}.  
The \texttt{cfs\_out\_o} mask is used for controlling the FPGA's GPIO inputs and outputs with already encoded PT.
\texttt{neorv32\_safira} is the core module for checking currently running tasks, managing and applying the PT, and performing related tasks for communication, context switches, and interrupts.

\subsection{Software}
\label{subc:software}

\noindent\textbf{RTOS.}
We use Zephyr RTOS, an open-source real-time operating system designed for resource-constrained platforms. Zephyr initializes threads corresponding to each task and manages execution using preemptive round-robin scheduling with fixed time slices.
Interrupts generated by the \shm or \sst preempt Zephyr to trigger secure execution. Importantly, Zephyr remains unaware of secure I/O operations, as all security-critical functionality is handled outside the OS. Once secure handling completes, control is returned to the RTOS, allowing interrupted tasks to resume execution transparently.

\noindent\textbf{Secure Software Task (\sst).}
The \sst is the first binary loaded by the secure bootloader and serves as the trusted runtime for all security-critical operations. It executes at the highest privilege level and is protected by the \shm. Its responsibilities include:
\textit{(1)} \textbf{System Initialization:} configuring system peripherals (e.g., UART), validating hardware modules, and establishing interrupt priorities;
\textit{(2)} \textbf{Secure Boot:} measuring and verifying the RTOS and user tasks before loading them into memory;
\textit{(3)} \textbf{Runtime Control:} handling non-maskable interrupts for secure I/O access, domain switching, and authenticated policy updates.

During runtime, upon receiving a policy-update interrupt, the \sst verifies the update and securely installs the new policy table into \shm-protected registers. Control is then returned to the RTOS, ensuring seamless continuation of normal task execution.

\noindent\textbf{User Tasks.}
To demonstrate multi-tenant operation, we implement three representative classes of tasks:
\begin{itemize}[leftmargin=*]
\item \textit{Actuator Tasks:} generate PWM signals to control a servo motor.
\item \textit{Sensor Tasks:} acquire and transmit data from peripherals such as DHT11 (humidity), LM35 (temperature), MQ2 (gas), and an OV7670 camera (via UART using an Arduino-based emulator).
\item \textit{Regular/Computational Tasks:} perform general-purpose computation without accessing secure I/O (e.g., MiBench benchmarks~\cite{guthaus2001mibench}).
\end{itemize}

Secure and regular tasks execute concurrently under Zephyr’s scheduler. The access policy table, maintained by the \sst and enforced by the \shm, determines which tasks can access specific sensors or actuators and for how long. Policy updates are delivered via a Bluetooth-based channel that emulates the provisioning gateway, enabling dynamic runtime reconfiguration of task permissions.

\section{Evaluation}  \label{sec:eval}

\subsection{Main Results}


We evaluate \sys on the DE0 development board, focusing on \textit{hardware efficiency} (area and power) and \textit{software footprint} (code size and binary size).

Table~\ref{tab:hw_performance} reports FPGA resource utilization across multiple configurations of \sys, compared against the baseline NEORV32 SoC. We evaluate three variants:
\textit{(1)} \textbf{Static \sys}, which enforces fixed access policies;
\textit{(2)} \textbf{Dynamic \sys}, which supports hardware–software policy updates without active tasks; and
\textit{(3)} \textbf{Dynamic \sys with Tasks}, which executes up to ten concurrent secure and non-secure tasks.

Importantly, hardware utilization is largely independent of task type (sensor, actuator, or computational), as each task instance relies on a common hardware substrate for boundary checking, context switching, and policy enforcement. This demonstrates that \sys scales with the number of tasks rather than their functionality, highlighting its efficiency for heterogeneous multi-tenant workloads.

\begin{table}[]
\centering
\caption{Comparison of FPGA resource utilization between \sys and Baseline (NEORV32 SoC). The percentage in parentheses is FPGA utilization.}
\label{tab:hw_performance}
\resizebox{0.95\columnwidth}{!}{%
\begin{NiceTabular}{|c||ccc|c|}
\CodeBefore 
   \rowcolor[HTML]{BFBFBF}{1,2} 
   \rowcolor[HTML]{e3e3e3}{5,6,9,10,13,14}
\Body
\hline
& \multicolumn{3}{c|}{\textbf{Area}} & \\
 \cline{2-4} 
  \multirow{-2}{*}{\textbf{Hardware}} & ALMs & ALUTs & Registers &  \multirow{-2}{*}{\textbf{Power [mW]}} \\
\hline
\textbf{NEORV32}  & \Block{2-1}{2598 (14\%)} & \Block{2-1}{3302} & \Block{2-1}{3488} & \Block{2-1}{200.08} \\
(Baseline)& & & & \\
\textbf{\sys}  & \Block{2-1}{319 (1.6\%)} & \Block{2-1}{486} & \Block{2-1}{633} & \Block{2-1}{4.57} \\
(Static no Task)& & & & \\
\textbf{\sys}  & \Block{2-1}{352 (1.9\%)} & \Block{2-1}{576} & \Block{2-1}{839} & \Block{2-1}{4.54} \\
(Dynamic no Task)& & & & \\ 
\textbf{\sys}  & \Block{2-1}{600 (3\%)} & \Block{2-1}{916} & \Block{2-1}{924} & \Block{2-1}{4.58} \\
(Dynamic 2 Tasks)& & & & \\
\textbf{\sys}  & \Block{2-1}{1585 (8\%)} & \Block{2-1}{2683} & \Block{2-1}{1597} & \Block{2-1}{4.65} \\
(Dynamic 10 Tasks)& & & & \\
\textbf{\sys}  & \Block{2-1}{117.56 ($<$1\%)} & \Block{2-1}{217.56} & \Block{2-1}{85.67} & \Block{2-1}{$\approx$0.01} \\
(Avg. per Task)& & & & \\
\hline
\end{NiceTabular}
}
\end{table}





\smallskip
\noindent\textbf{Area and Power Overhead.} As shown in Table~\ref{tab:hw_performance}, the dynamic configuration of \sys incurs less than 12\% total area overhead compared to the baseline NEORV32 SoC, with a per-task overhead below 5\%. Even with ten concurrent tasks, the design occupies only 8\% of the FPGA resources, demonstrating strong scalability for multi-tenant workloads.

The average power overhead remains under 2\%, primarily driven by CPU activity and interrupt handling. Additional per-task dynamic power is negligible, indicating that \sys scales efficiently with increasing task concurrency.

\smallskip
\noindent
\textbf{Software Overhead.}
Table~\ref{tab:sw_performance} summarizes the software footprint of \sys, including code size and memory usage. Compared to the baseline Zephyr RTOS, the \sst introduces modest code additions and \textit{negligible RAM overhead}, as all sensitive state is maintained within hardware-protected registers to ensure confidentiality and integrity.

The dynamic \sst binary is only 6.9 KB, corresponding to approximately 38\% of the Zephyr RTOS binary. When application tasks are included, this overhead reduces to roughly 9\% of the total system binary. ROM usage follows a similar trend, while RAM overhead remains effectively zero.

\begin{table}[t]
\centering
\caption{\sys software implementation results (sizes are in KB and averaged across tasks). }
\label{tab:sw_performance}
\resizebox{0.95\columnwidth}{!}{%
\begin{NiceTabular}{|c||c|c|cc|}
\CodeBefore 
   \rowcolor[HTML]{e3e3e3}{5,6,9,10}
   \rowcolor[HTML]{BFBFBF}{1,2} 
\Body
\hline
 &  &  & \multicolumn{2}{c|}{\textbf{Memory Footprint}} \\
 \cline{4-5} 
\multirow{-2}{*}{\textbf{Software}}& \multirow{-2}{*}{\textbf{Lines of Code}} & \multirow{-2}{*}{\textbf{Size of ELF Binary}} & ROM & RAM \\
\hline
\textbf{\sys}  & \multirow{2}{*}{1,329} & \multirow{2}{*}{6.40} & \multirow{2}{*}{6.4} & \multirow{2}{*}{$\approx$0} \\
(Static) & & & & \\
\textbf{\sys} & \multirow{2}{*}{2,775} & \multirow{2}{*}{6.90} & \multirow{2}{*}{6.89} & \multirow{2}{*}{$\approx$0} \\
(Dynamic)& & & & \\
\textbf{Zephyr}  & \multirow{2}{*}{22,066} & \multirow{2}{*}{18.18} & \multirow{2}{*}{17.48} & \multirow{2}{*}{15.98} \\
(Baseline) & & & & \\ 
\textbf{Zephyr}  & \multirow{2}{*}{24,038} & \multirow{2}{*}{73.95} & 
\multirow{2}{*}{18.17} & \multirow{2}{*}{21.04} \\
(with Tasks) & & & & \\

\hline
\end{NiceTabular}
}
\end{table}

\begin{figure}
\begin{minipage}{0.235\textwidth}
         \centering

\begin{tikzpicture}[scale=0.5, font=\scriptsize\bfseries]
    \begin{axis}[
        ymin=0, ymax=200,
        ybar,
        enlarge x limits=0.15,
        bar width=0.7cm,
        legend pos=north west,
        xlabel={(a)},
        ylabel near ticks,
        ylabel={Overhead (\%)},
        symbolic x coords={0 Task, 2 Tasks, 10 Tasks, per Task},
        xtick=data,
        ytick={0,20,40,60,80,100,120,140,160,180,200},
        tick label style={font=\large},
        label style={font=\large},
        legend style={font=\large},
        nodes near coords style={font=\large},
        nodes near coords align={vertical},
        ymajorgrids=true,
        grid style=dashed,
        legend image code/.code={
            \draw [#1] (0cm,-0.1cm) rectangle (0.2cm,0.25cm);
        },
    ]
        \addplot [
            color=red!50!cyan,
            pattern=north east lines,
            pattern color=red!50
        ] coordinates {
            (0 Task,49)
            (2 Tasks,75.45)
            (10 Tasks,181.22)
            (per Task,13.22)
        };

        \addplot [
            color=black!50!cyan,
            fill=black!50
        ] coordinates {
            (0 Task,11.9)
            (2 Tasks,18.76)
            (10 Tasks,62.1)
            (per Task,4.3)
        };

        \legend{Aion~\cite{alder2021aion}, Dyn. \sys}
    \end{axis}
\end{tikzpicture}

\end{minipage}
\begin{minipage}{0.235\textwidth}
    \centering
\begin{tikzpicture}[scale=0.5,font=\large]
    \begin{axis}[
        ymin=0, ymax=100,  
        ybar, 
         ylabel style={font=\large},
        bar width=0.7cm,
        enlarge x limits=0.5,
        legend pos=north west,  
        xlabel={(b)},
        ylabel={Overhead (\%)},
        symbolic x coords={Memory, Runtime}, 
        xtick=data,
        ytick={0, 10, 20, 30, 40, 50, 60, 70, 80, 90, 100},
        nodes near coords, 
        nodes near coords align={vertical},
        tick label style={font=\large},
        label style={font=\large},
        legend style={font=\large},
        nodes near coords style={font=\large},
         ylabel near ticks,
        ymajorgrids=true,
        grid style=dashed,
        legend image code/.code={
           \draw [#1] (0cm,-0.1cm) rectangle (0.2cm,0.25cm);
        },
    ]
        \addplot [color=red!50!cyan, pattern=north east lines, pattern color=red!50] 
        coordinates{(Memory, 13.7) (Runtime, 13.1)};
        \addplot [color=blue!50!cyan, pattern=grid, pattern color=blue!50] 
        coordinates {(Memory, 41.1) (Runtime, 52.7)};
        \addplot [color=black!50!cyan, fill=green!50] 
        coordinates {(Memory, 8.6) (Runtime, 14.1)};
        \addplot [color=black!50!cyan, fill=black!50] 
        coordinates {(Memory, 8.9) (Runtime, 14.9)};
        \legend{RT-TEE~\cite{wang2022rt}, PISTIS~\cite{grisafi2022pistis}, Static \sys, Dynamic \sys}
    \end{axis}
\end{tikzpicture}
\end{minipage}
\small
\caption{\small (a) Area overhead, (b) Memory and runtime overhead (lower is better) for \sys vs. the state-of-the-art.}
    \label{fig:runtime}
\end{figure}
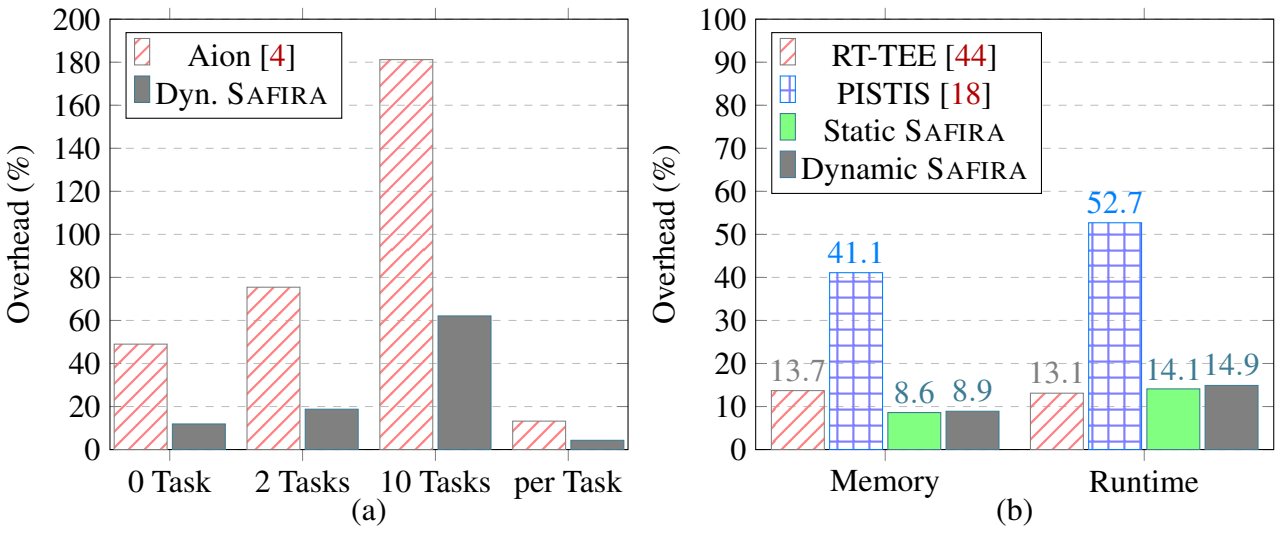

Figure~\ref{fig:runtime} (b) compares \sys with pure software TEEs such as RT-TEE~\cite{wang2022rt} and PISTIS~\cite{grisafi2022pistis}.
\sys outperforms PISTIS in both memory and runtime overhead since most security operations are implemented in hardware. Compared to RT-TEE, \sys achieves comparable runtime latency despite providing finer-grained control and dynamic policy enforcement.
The small memory cost arises mainly from SST’s single-threaded handling of security functions, avoiding the duplication of services found in prior work.

\subsection{Comparison with Prior Work}

We compare \sys against the state-of-the-art hybrid TEE Aion~\cite{alder2021aion}, which extends Sancus~\cite{noorman2017sancus}. Since Aion uses a different baseline (TI openMSP430), we normalize all overheads relative to their respective architectures.

As shown in Figure~\ref{fig:runtime} (a), \sys achieves significantly lower area overhead both overall and per task while providing stronger security features such as dynamic policy updates and fine-grained I/O control.
This efficiency stems from \sys integrated hardware–software partitioning: whereas Aion and Sancus replicate cryptographic engines and memory isolation units in hardware, \sys consolidates them into the \shm and delegates dynamic management to the \sst.


\subsection{Runtime Performance}

\label{subc:perf}

We analyze the latency of \sys across its key operational states: initialization, boot, interrupt handling, domain switch, I/O access, and policy update.
Table~\ref{tab:case} lists the number of CPU cycles per event for both secure and non-secure execution.

\begin{table}[t]
\centering
\renewcommand{\arraystretch}{1.5}
\footnotesize
\caption{Latency (in cycles) for different security-related events compared to non-secure (normal) in \sys.}
\newcolumntype{g}{>{\columncolor[HTML]{e3e3e3}}c}
\newcolumntype{h}{>{\columncolor[HTML]{BFBFBF}}l}
\resizebox{\columnwidth}{!}{
\begin{NiceTabular}{|l|l|cgcgcgc|}
   \hline
     \multicolumn{2}{|>{\columncolor[HTML]{BFBFBF}}l|}{\textbf{Event}} & Init. & Boot &  Int. & I/O & Switch & Driver & PT Upd. \\ \hline

    \cellcolor[HTML]{BFBFBF}\textbf{Latency} & \cellcolor[HTML]{BFBFBF}Norm. & N/A & 1259 & 209 & 121 & 1362 & 279 & N/A \\ \cline{2-9}

    \cellcolor[HTML]{BFBFBF}\textbf{} & \cellcolor[HTML]{BFBFBF}Sec. & 2333 & 1280 & 211 & 123 & 1365 & 334 & 540 \\
    \hline
\end{NiceTabular}
}
\label{tab:case}%
\end{table}

Overall, the runtime overhead is negligible. Secure I/O access and interrupt handling add only 1–2 cycles, while secure domain switches cost just 3 extra cycles compared to the normal mode, orders of magnitude lower than the 187-cycle penalty reported by TyTAN~\cite{brasser2015tytan}.
The policy update operation, unique to \sys, completes in 540 cycles ($<$1 ms at 50 MHz), satisfying real-time constraints for embedded systems.
%



\subsection{Case Study}

\begin{figure}
    \centering
    \includegraphics[width=.95\columnwidth]{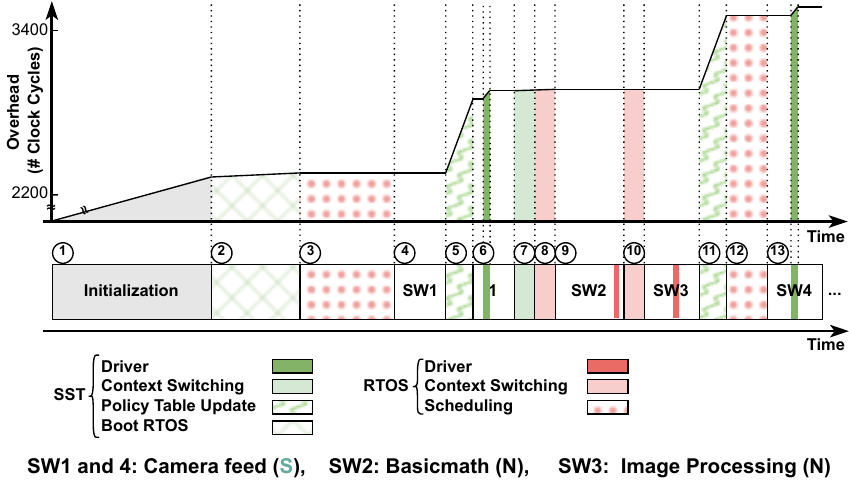} 
    \caption{Timeline of an end-to-end example. The cumulative graph illustrates the overhead of each process in clock cycles.} 
    \label{fig:e2e}
\end{figure}

To demonstrate the end-to-end operation of \sys, we evaluate a mixed workload consisting of four software tasks (SW1--SW4), as illustrated in Fig.~\ref{fig:e2e}. SW1 performs secure camera I/O access, while SW2 and SW3 execute regular computational workloads (basic arithmetic and image processing using the \textit{Susan} benchmark~\cite{guthaus2001mibench}), respectively. SW4 represents a temporary task belonging to a different remote user that requires secure access to the same camera, triggering a dynamic access policy update.

The execution begins with \textcircled{\footnotesize1} \textit{Initialization}, during which the secure bootloader verifies and loads the \sst. User authentication, key exchange, and task provisioning are completed beforehand during the offline phase. Next, \textcircled{\footnotesize2} the RTOS boots, and \textcircled{\footnotesize3} begins scheduling tasks according to their priorities and resource availability. Initially, \textcircled{\footnotesize4} all secure I/O accesses are denied under the default policy. Upon receiving the first authenticated \textit{Page Table update} \textcircled{\footnotesize5}, \sys activates three periodic tasks (SW1--SW3), including one secure and two regular tasks, and establishes their corresponding access permissions.

During execution, \textcircled{\footnotesize6} the \sst performs driver verification for the secure camera task (SW1), while the \shm enforces its I/O access permissions. When transitioning away from SW1, \textcircled{\footnotesize7} \sys performs a \textit{secure context switch}, preserving the protected task state and clearing sensitive registers before returning control to the RTOS. Subsequently, \textcircled{\footnotesize8} the RTOS restores the context of the next scheduled task. Since SW2 and SW3 are regular computational tasks, \textcircled{\footnotesize9} their execution is managed by the RTOS, and \textcircled{\footnotesize10} transitions between them require only conventional context switching, avoiding unnecessary secure execution overhead.

The scenario then demonstrates dynamic resource reassignment. Upon receiving a new policy-update request \textcircled{\footnotesize11}, the \sst authenticates the update and reconfigures the \shm-protected policy table to authorize SW4, a temporary task belonging to another remote user. Following the update, \textcircled{\footnotesize12} the RTOS reschedules the active tasks, and \textcircled{\footnotesize13} SW4 executes with its newly granted camera access permissions. Throughout this transition, \sys enforces temporal exclusivity, preventing unauthorized access to the shared sensor.

The complete sequence incurs only \textit{3561 clock cycles} ($\sim$71.2\,$\mu$s at 50\,MHz), or \textit{1228 cycles} ($\sim$24.6\,$\mu$s) excluding initialization. These results demonstrate that \sys supports secure multi-tenant execution, dynamic I/O policy reconfiguration, and temporal isolation with low management overhead, making it suitable for latency-sensitive autonomous systems.

\section{Conclusion}

This work presented \sys, a lightweight security architecture that enables \textit{trustworthy, fine-grained I/O access control} in multi-tenant embedded systems. By combining hardware-enforced isolation with a minimal trusted runtime, \sys provides strong \textit{spatial and temporal access guarantees} even in the presence of a fully compromised operating system.

Our design departs from prior approaches by supporting \textit{dynamic policy enforcement} and \textit{time-shared access} to sensors and actuators, addressing a critical gap in existing TEE-based and automotive security architectures. Through an FPGA-based prototype, we demonstrate that \sys achieves these guarantees with modest hardware and software overhead, making it practical for real-world deployment.

\sys offers a viable foundation for securing shared I/O in emerging systems such as autonomous platforms and software-defined vehicles, where multiple untrusted workloads must safely coexist and interact with critical sensing and actuation resources.




\bibliographystyle{plain}
\bibliography{references}
\end{document}